\documentclass[longbibliography,twocolumn]{revtex4-1}

\usepackage{float}
\usepackage{graphicx}
\usepackage{dcolumn}
\usepackage{bm}
\usepackage{hyperref}
\usepackage{amsmath, amssymb}
\usepackage{mathtools}
\usepackage{color}
\usepackage[none]{hyphenat}
\usepackage{placeins}

\hypersetup{pdftex,
  breaklinks=true,
  colorlinks=true,
  urlcolor=blue,
  linkcolor=blue,
  citecolor=blue,
  }

\begin{document}

\title{First-Principles Insights into the Optical Response of the MOF-5 Metal-Organic Framework for Gas Sensing Applications}  

\author{Pedro H. Souza}
\author{Walter Orellana}
\email{worellana@unab.cl}
\affiliation{Departamento de F\'isica y Astronom\'ia, Facultad de Ciencias Exactas, Universidad Andres Bello, 
Sazi\'e 2212, Santiago 8370136, Chile}

\date {\today}

\begin{abstract}
Precise molecular-scale gas sensing relies on detecting subtle perturbations in the host material's electronic states and optical 
excitations induced by guest adsorption. Here, we combine hybrid density functional theory and time-dependent Hartree-Fock calculations 
to investigate the structural, electronic, and optical response of the MOF-5 metal-organic framework [Zn$_4$O(BDC)$_3$, BDC = benzodicarboxylate] for detecting toxic gases (CO, CO$_2$, NO, NO$_2$, SO$_2$) and common atmospheric species (N$_2$, O$_2$, H$_2$O). Although the physisorption of NO, NO$_2$, SO$_2$, and O$_2$ is weak, dominated by dispersive interactions with adsorption energies ranging from $-0.16$ to $-0.26$~eV, these molecules induce discrete in-gap states that generate strong and selective optical features 
in the visible range. These pronounced absorption characteristics, absent for CO$_2$, CO, N$_2$, and H$_2$O, reveal a clear spectral fingerprint for discriminating toxic gases. Furthermore, X-ray photoelectron spectroscopy simulations show significant core-level shifts for SO$_2$, NO$_2$, NO, and O$_2$, corroborating the strong perturbation of the MOF-5 electronic structure by these species. Our findings demonstrate that MOF-5 exhibits highly selective and tunable optical responses, positioning it as a promising platform for next-generation molecular gas sensing technologies.
\end{abstract}

\maketitle

\newpage
\section{Introduction}

Toxic gases such as carbon monoxide (CO), nitrogen dioxide (NO$_2$), and sulfur dioxide (SO$_2$) are hazardous 
air pollutants released predominantly from fossil fuel combustion, industrial processes, and vehicular emissions. 
Their presence, even at trace levels, poses serious risks to human health and the environment. CO is a silent 
asphyxiant that binds to hemoglobin with high affinity, while NO$_2$ and SO$_2$ are strong oxidizing agents that irritate 
the respiratory system and contribute to secondary pollutants such as ozone, nitric acid, and sulfates. Given their 
critical impact on urban air quality, the real-time detection of these gases at parts-per-million (ppm) to parts-per-billion 
(ppb) concentrations is a technological imperative.

From a materials science perspective, the development of selective, sensitive, and stable gas sensors remains 
a central challenge. Conventional metal oxide semiconductors\cite{jiayue2025}  and electrochemical 
sensors,\cite{williams2020} while widely used, often suffer from issues related to operating temperature, 
cross-sensitivity, and long-term drift. In recent years, significant efforts have focused on designing novel functional 
materials, including low-dimensional nanostructures, conducting polymers, and porous frameworks, that offer enhanced 
surface area, tunable electronic properties, and molecular-level selectivity.

Among these, materials such as metal-organic frameworks (MOFs),\cite{huang2022} two-dimensional materials 
like graphene\cite{pena2023} and MXenes,\cite{donghang2024} and hybrid nanocomposites are emerging as promising 
candidates for next-generation gas sensing platforms. These materials leverage mechanisms such as charge transfer, 
chemisorption, optical absorption, and resonance frequency shifts to detect target analytes. The integration of such 
materials into advanced sensor architectures, including chemiresistive, optical, and piezoelectric transducers, is paving 
the way for high-performance toxic gas sensors capable of operating under ambient or harsh environmental conditions.

Particularly, MOFs offer nanoscale confined spaces with tailored shapes and surface functionalities that enable 
selective guest-host interactions, enhancing sensing performance and revealing previously unexplored mechanisms.
\cite{qiaowu2024,yifangzhao2025} Their optical sensing capabilities arise from a combination of guest-host 
interactions, excited-state processes, and confinement effects, which produce distinctive optical behaviors.
\cite{gutierrez2022} Notably, Zr-based MOFs (MOF-808) with Cu single sites exhibit excellent luminescent sensing of 
low-concentration NO$_2$.\cite{velilla2023} Ni- and Mg-based MOFs (dobpdc) have demonstrated SO$_2$ capture 
and fluorescence detection,\cite{ahumada2022,cervantes2023} while Cu-based MOFs (UPC-21) enable high-sensitivity 
fluorescence detection of nitroaromatic compounds.\cite{mzhang2016}
Although much experimental works have characterized MOF sensing behavior, comparatively few studies have focused 
on the fundamental theoretical aspects of host-guest interactions, which are crucial for understanding and optimizing 
their sensing capabilities.

In this work, we employ accurate density functional theory (DFT) calculations to investigate the structural, electronic, 
and optical properties of guest molecules (CO, CO$_2$, NO, NO$_2$, SO$_2$, N$_2$, O$_2$, and H$_2$O) confined 
within the MOF-5 metal-organic framework [Zn$_4$O(BDC)$_3$, BDC = benzodicarboxylate]. This comprehensive 
theoretical analysis elucidates how molecular adsorption modifies the electronic structure and optical response of MOF-5, 
providing fundamental insights for the rational design of MOF-based gas-sensing platforms. Our results reveal that, 
despite generally weak host-guest interactions, specific toxic gases induce significant perturbations in the electronic 
structure. In particular, NO, NO$_2$, and SO$_2$ introduce discrete energy levels within the MOF-5 band gap, resulting 
in distinctive optical absorption features in the visible range. These findings open promising avenues for photoluminescence-based 
gas detection, as the emergence of such states can give rise to characteristic emission signatures under optical excitation.

\section{Computational details}

Spin-polarized density functional theory (DFT) calculations were performed using the Vienna Ab initio Simulation 
Package (VASP 6.5).\cite{vasp} Geometry optimizations and electronic structure calculations employed the screened 
hybrid functional HSE06, incorporating 25\% exact exchange.\cite{hse03,hse06} Long-range dispersive van der Waals 
interactions were included via the D3 correction of Grimme et al. \cite{grimme2010} The projector augmented-wave (PAW) 
method was used to describe the interaction between core and valence electrons. \cite{blochl1994} All simulations utilized 
a plane-wave energy cutoff of 400~eV, with Brillouin zone sampling performed on a $2\times2\times2$ Monkhorst-Pack 
$k$-point mesh.\cite{monkhorst1976} Convergence tests for both the cutoff energy and $k$-point density confirmed the 
accuracy and reliability of the results, as shown in Figures~S1 and S2 of Supplemantal Material.\cite{SM} The MOF-5 crystalline 
structure was modeled using a reduced unit cell containing 53 atoms. Full geometry optimization was performed until the 
residual forces on all atoms were below 0.025~eV/\AA, with electronic self-consistency achieved at a convergence 
threshold of 10$^{-5}$~eV. Band structure calculations demonstrated that the electronic properties obtained with the 
reduced unit cell are consistent with those previously obtained for the full 424-atom unit cell using the same methodology,
\cite{walter2024} as shown in Figures~S3 and S4.

The optical response was investigated using the time-dependent Hartree-Fock (TDHF) approach, which explicitly 
accounts for electron-hole interactions and many-body effects in the excited states. In this framework, TDHF calculations 
were carried out on top of ground-state wavefunctions and energies obtained from HSE06 hybrid functional calculations. 
The HSE06 functional provides an accurate description of the electronic band structure by incorporating a 
fraction of exact Hartree-Fock exchange into the generalized gradient approximation. This combined approach has been 
shown to be both accurate and computationally efficient for describing optical excitations in the linear-response regime
of large systems.\cite{bernasconi2012,paier2008} Given the large size of the reduced MOF-5 unit cell, $\Gamma$-point 
sampling was employed, which is sufficient for accurately reproducing the optical absorption spectra.
 \begin{figure}[t]
 \centering
    \includegraphics[width=8cm]{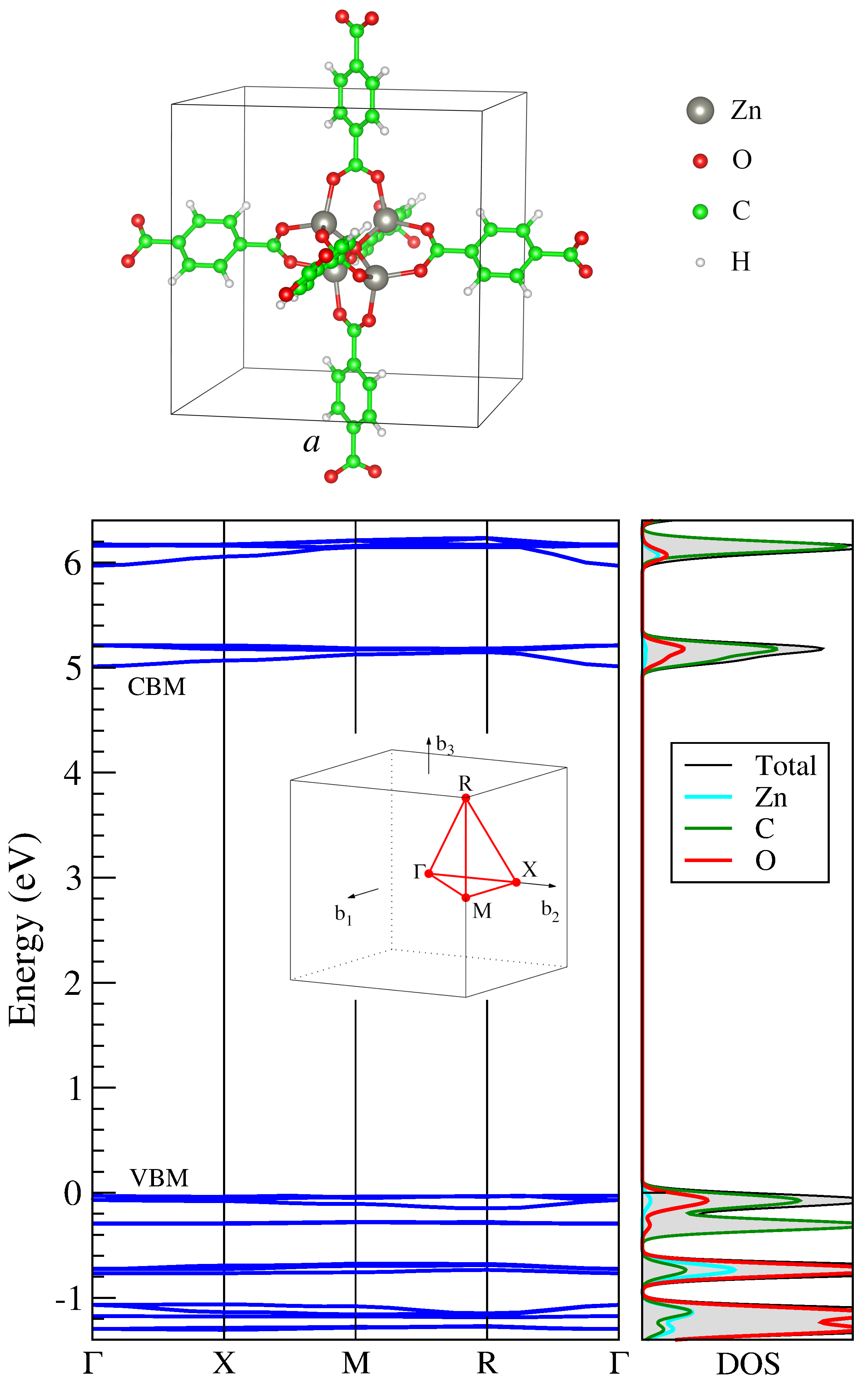}
    \caption{Atomic geometry, band structure and density of states (DOS) resolved by atomic species 
    of MOF-5 in the reduced unit cell representation. The inset depicts the high-symmetry $k$-points in 
    the simple-cubic first Brillouin zone. The valence band maximum (VBM) is set to 0~eV.}
   \label{f1}
\end{figure} 

X-ray photoelectron spectroscopy (XPS) 
core-level shift simulation were carried out within the DFT framework using the difference in the self-consistent field 
($\Delta$SCF) method \cite{clsvasp1,clsvasp2}. In this approach, the binding energy of a given core electron is determined 
as the total energy difference between the initial $N$-electron ground state (non-ionized) and the final $(N-1)$-electron state 
in which one electron is removed from the specific core level \cite{vines2018}. The absolute magnitude of the binding energy  
depends on the functional employed, while its relative shifts remain fairly reliable \cite{takahashi2004}. Consequently, we 
adopted the experimentally reported binding energy  values of MOF-5 as references: Zn-2$p_{3/2}$ (1022 eV) and O-1$s$ 
(531.09 eV).\cite{rivera2016} A Gaussian broadening of 1~eV was applied to construct the spectra. This method explicitly 
incorporates final-state effects associated with core-hole relaxation, yielding more accurate core-level energies compared to 
single-particle eigenvalues.

Finally, data processing and visualization were performed using the VASPKIT \cite{vaspkit} and VESTA \cite{vesta} software 
packages, respectively.

\section{Results and Discussion}
\subsection{Structural and electronic properties of MOF-5}

The MOF-5 crystal structure in the reduced cubic unit-cell representation is shown in Figure~\ref{f1}, with an equilibrium lattice 
constant of $a =12.748$~\AA. In this model, Zn$_4$O tetrahedral clusters are connected by six 1,4-benzenedicarboxylate (BDC) 
ligands. This reduced configuration corresponds to one octant of the complete MOF-5 unit cell. In the reduced model, the BDC 
ligands adopt a symmetrical arrangement, in contrast to the antisymmetrical configuration observed in the full unit cell. 
Nevertheless, the electronic band structures of both models remain qualitatively consistent for pristine MOF-5 and for MOF-5 
containing a guest molecule, as shown in Figure~S3 and S4. Previous studies have also demonstrated that calculations based 
on the MOF-5 fragment are in good agreement with experimental results.\cite{min2012,yun2010}

Figure~\ref{f1} also shows the electronic band structure of MOF-5, plotted along the high-symmetry k-points of the simple cubic 
Brillouin zone, together with the atom-resolved density of states (DOS). The band structure exhibits flat, dispersionless bands, a 
characteristic feature of most MOF materials. The calculated band gap of 5.0~eV is in close agreement with previous 
hybrid-functional results for the full unit cell, which reported a value of 4.8~eV.\cite{walter2024} The DOS analysis reveals that 
the frontier orbitals namely, the valence band maximum (VBM) and conduction band minimum (CBM), originate primarily from the 
organic ligands, whereas the Zn-derived states lie approximately 0.8~eV below the VBM, as shown in the DOS plot.

\subsection{Structural, electronic and optical properties of MOF-5 with guest molecules}

 \begin{figure*}[]
 \centering
    \includegraphics[width=14cm]{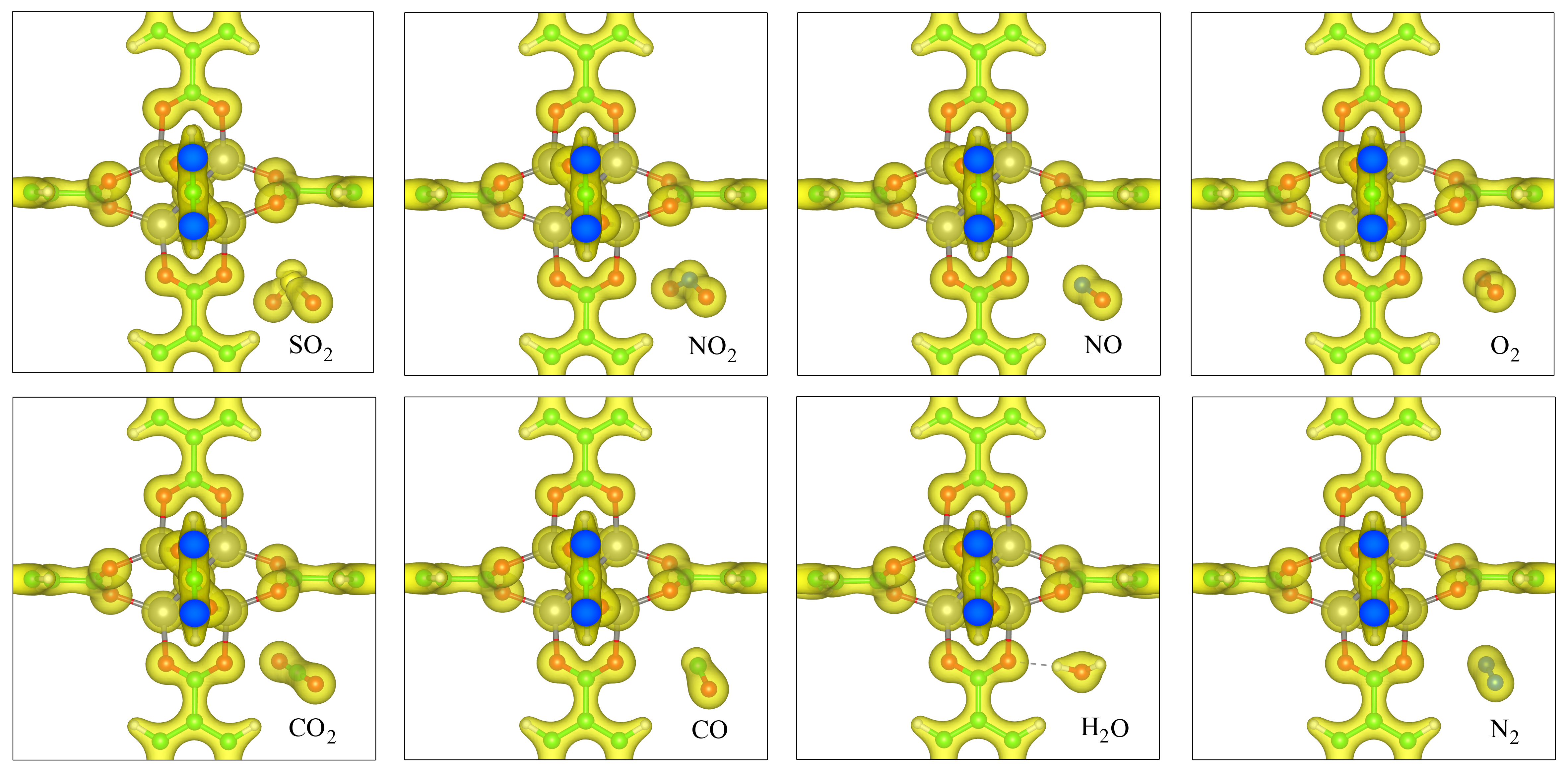}
    \caption{Total charge density of MOF-5 with guest molecules at their equilibrium geometries. The isosurface values is 
    set to $\rho_{\rm total} = 0.15~e/a_0^3$.}
   \label{f2}
\end{figure*}

We performed a Bader charge analysis for each guest molecule adsorbed in MOF-5 to evaluate the redistribution 
of electronic charge upon adsorption. The charge density difference ($\Delta \rho$) between the MOF-5 framework 
containing a guest molecule with respect to its isolated components was computed, and the resulting plots are shown 
in Figure~S7. 
The analysis reveals that the polar molecules SO$_2$ and H$_2$O induce a pronounced charge redistribution both 
within the adsorbed molecule and in the neighboring atoms of the MOF-5 framework. This behavior indicates a 
predominantly electrostatic interaction between the guest and the host, albeit without significant net charge transfer. 
In contrast, the slightly polar (NO$_2$, NO, and CO) and nonpolar (CO$_2$, O$_2$, and N$_2$) molecules exhibit 
only minor charge rearrangements in the host, consistent with adsorption dominated by van der Waals interactions.

Overall, these results demonstrate that molecular adsorption on MOF-5 is primarily dispersive (van der Waals) in nature, 
as evidenced by the absence of appreciable charge transfer in the Bader analysis. Nevertheless, for polar molecules 
such as SO$_2$ and H$_2$O, local polarization effects are evident, suggesting that dispersive interactions are 
complemented by electrostatic contributions arising from dipole-dipole alignment between the framework oxygen atoms 
and the adsorbed species.

Toxic molecules interact weakly with the MOF-5 framework, with binding energies ranging from $-0.26$~eV for SO$_2$ to 
$-0.14$~eV for CO. The distances between these molecules and the nearest host atoms are approximately 3~\AA\ or larger. 
Among the atmospheric species, O$_2$ exhibits the strongest interaction with the framework, with a binding energy of 
$-0.55$~eV, while retaining its triplet ground state. The corresponding singlet state lies 0.45~eV higher in energy. In the 
case of H$_2$O, a hydrogen bond is formed between a framework oxygen atom and a hydrogen atom of the molecule, with 
a bond length of 1.9~\AA\ and a binding energy of $-0.20$~eV. By contrast, N$_2$ shows the weakest interaction, with a 
binding energy of $-0.13$~eV. Additionally, molecules with an unpaired electron (NO$_2$, NO, and O$_2$) preserve their 
magnetic moments within the MOF-5 structure, as shown in Figure~S8. A summary of the structural and electronic properties 
of MOF-5 with guest molecules is provided in Table~\ref{t1}.

 \begin{figure*}[]
 \centering
    \includegraphics[width=14cm]{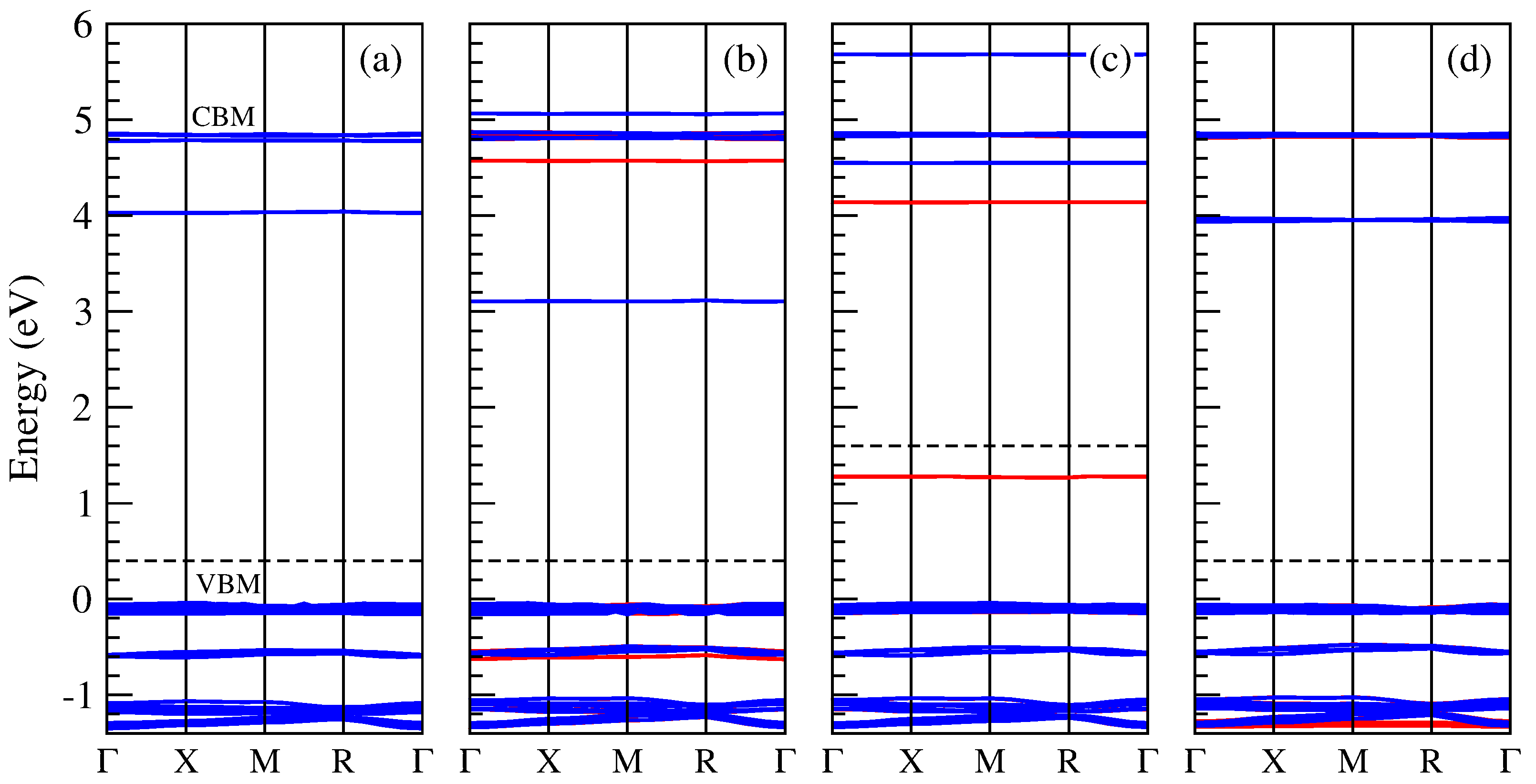}
    \caption{Band structure calculations of MOF-5 with adsorbed guest molecules: (a) SO$_2$, (b) NO$_2$,
    (c) NO, and (d) O$_2$. The valence band maximum is set at 0 energy. The dashed line indicates 
    the Fermi energy. Red and blue lines represent spin-up and spin-down bands.}
   \label{f3}
\end{figure*}
Figure~\ref{f3} presents the electronic band structure of MOF-5 with adsorbed SO$_2$, NO$_2$, NO, and O$_2$ 
molecules at their equilibrium positions. These adsorbates introduce distinct energy levels within the MOF-5 band gap. 
Specifically, SO$_2$ introduces an empty state located approximately 4.0~eV above the valence band maximum (VBM) 
[Fig.2(a)]. NO$_2$ give rise to two empty states at VBM + 3.1~eV and VBM + 4.6~eV [Fig.2(b)]. NO introduces an 
occupied state at VBM + 1.3~eV, together with two empty states at VBM + 4.18~eV and VBM + 4.6~eV [Fig.2(c)]. 
Finally, O$_2$ introduces two, almost degenerated, empty states at around VBM + 3.95~eV [Fig.~2(d)]. The presence 
of these molecule-specific states within the band gap provides characteristic electronic fingerprints that enable their 
identification. An exception is O$_2$, whose characteristic states closely resembles that of SO$_2$, potentially leading 
to interference. In contrast, CO$_2$, CO, N$_2$, and H$_2$O do not significantly affect the electronic structure of MOF-5, 
as they do not introduce gap states, as evidenced by the band structure calculations shown in Figure~S9.

\begin{figure}[]
 \centering
    \includegraphics[width=8cm]{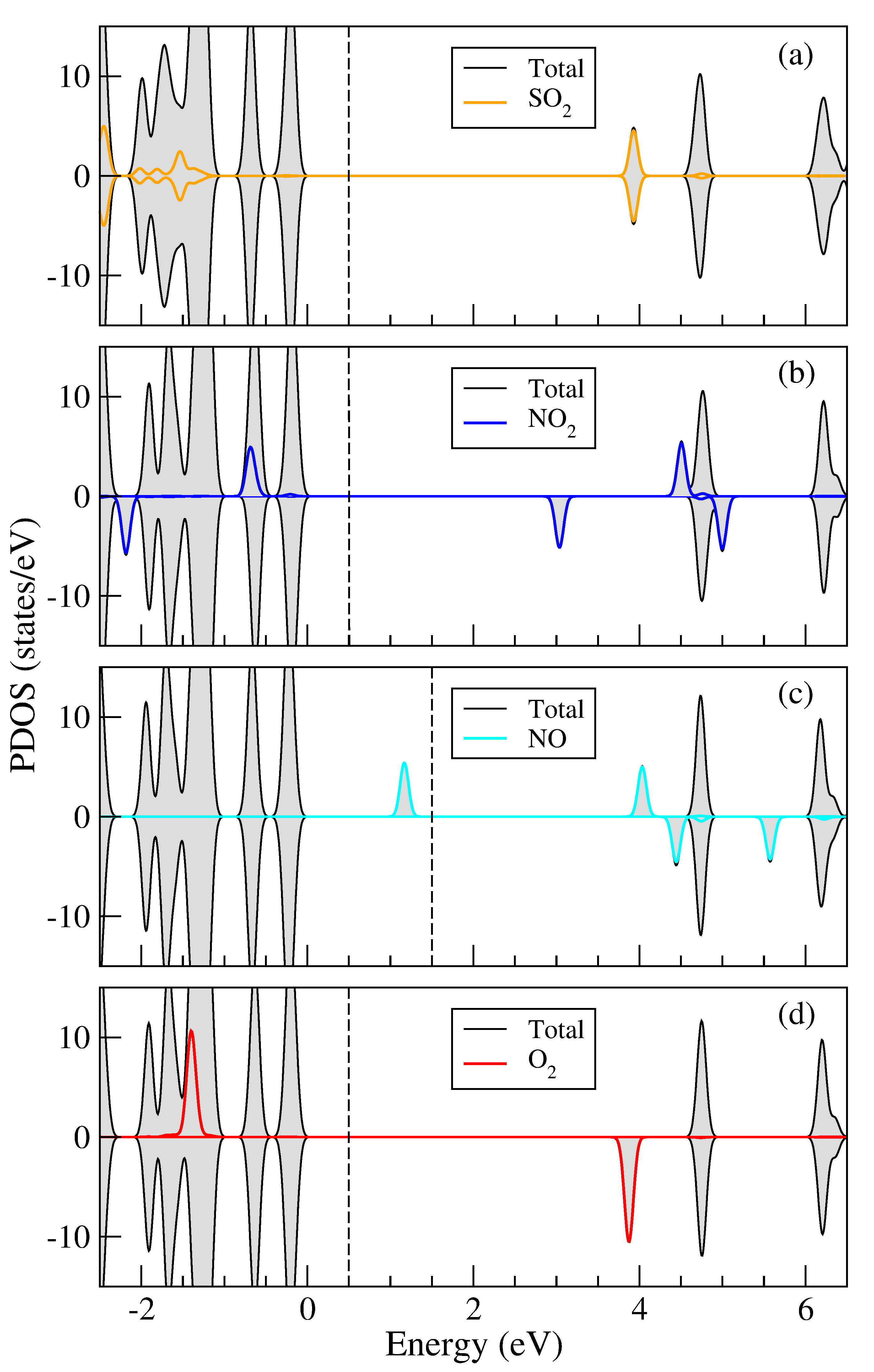}
    \caption{Projected density of states (PDOS) of MOF-5 with adsorbed guest molecules: (a) SO$_2$, (b) NO$_2$, (c) NO, and 
    (d) O$_2$. The valence band maximum is set at 0 energy. The dashed line indicates the Fermi energy and the gray area
    represents host (MOF-5) density of states. Positive and negative PDOS represent majority and minority spin states.}
   \label{f4}
\end{figure}

Figure~\ref{f4} presents the spin-polarized projected density of states (PDOS), which further highlights the differences 
between the guest molecules and the host MOF-5 states at equilibrium. For the adsorbed SO$_2$, the band-gap state 
is spin-degenerate, whereas for NO$_2$, NO, and O$_2$, the band-gap states exhibit pronounced splitting between the 
spin-up and spin-down components. The PDOS of the remaining guest molecules are shown in Figure~S10, confirming 
that CO$_2$ and CO do not introduce band-gap states, indicating that these species cannot be detected by this method. 
Similarly, N$_2$ and H$_2$O display the same behavior, suggesting that they will not interfere with the detection of 
SO$_2$, NO$_2$, and NO.

\begin{table*}[]
\caption{Equilibrium distance between the guest molecule and the nearest-neighbor Zn and O host atoms ($d$), 
molecule adsorption energy ($E_{b}$), HOMO-LUMO energy ($E_{\rm HL}$), magnetic moment ($m$),
absorption photon energy ($E_{ph}$), and their corresponding wavelength ($\lambda$).}
\begin{ruledtabular}
\begin{tabular}{lccccccc}
 Molecule & $d_{\rm Zn-Mol}$ (\AA) & $d_{\rm O-Mol}$ (\AA) & $E_{b}$ (eV) & $E_{\rm HL}$ (eV) & $m$ ($\mu_{\rm B}$) & $E_{ph}$ (eV) & $\lambda$~ (nm)\\
\hline
SO$_2$     & 3.84  & 2.85 & $-0.26$ & 4.0 & 0.0 & 2.56, 3.13 & 484, 396\\ 
NO$_2$     & 3.98  & 3.17 & $-0.18$ & 3.1 &1.0 & 1.29, 3.06 & 961, 405\\
CO$_2$     & 4.08  & 3.13 & $-0.17$ & 4.9 & 0.0 & -- & --\\
CO             & 3.91  & 3.18 & $-0.14$ & 4.9 & 0.0 & -- & --\\
NO             & 3.91  & 3.05 & $-0.16$ & 2.7 & 1.0 & 2.03, 3.56 & 611, 348 \\
N$_2$        & 4.06  & 3.33 & $-0.13$ & 4.9 &0.0 & -- & --\\
O$_2$        & 3.98  & 3.25 & $-0.55$ & 4.0 & 2.0 & 2.10, 2.35 & 590, 528\\
H$_2$O     & 3.01  & 1.90 & $-0.20$ & 4.9 & 0.0 & -- & --\\
\end{tabular}
\end{ruledtabular}
\label{t1} 
\end{table*}
 \begin{figure}[]
 \centering
    \includegraphics[width=8cm]{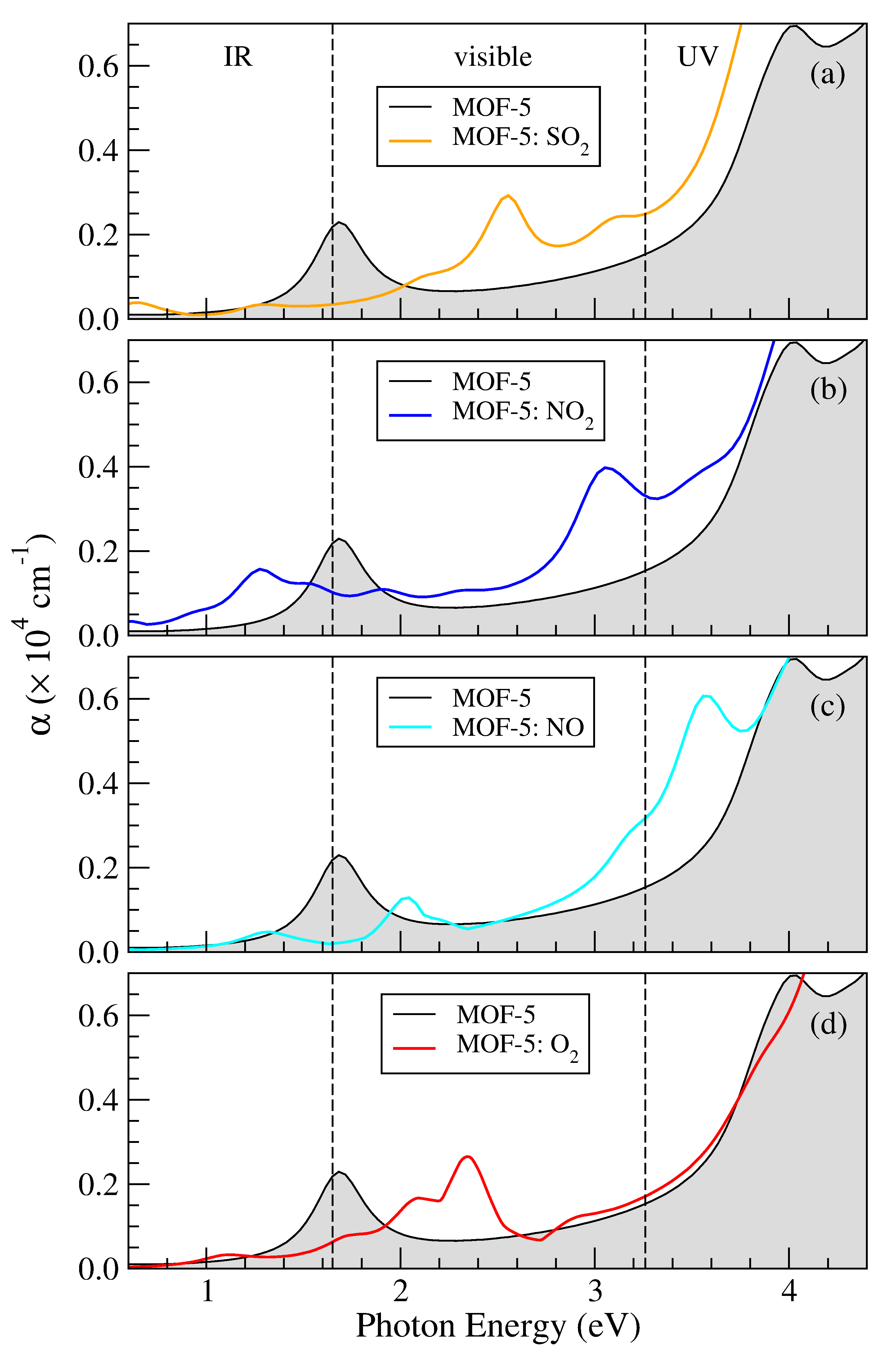}
    \caption{Absorption coefficient ($\alpha$) of MOF-5 with adsorbed guest molecules: (a) SO$_2$, (b) NO$_2$, (c) NO, 
    and (d) O$_2$. The gray region indicates the absorption spectrum of pristine MOF-5.}
   \label{f5}
\end{figure}

Figure~\ref{f5} shows the absorption coefficients calculated using the TDHF approach for guest molecules that introduce 
energy levels within the MOF-5 band gap, along with the optical response of the pristine framework. The pristine MOF-5 
exhibits an optical onset near 4.0~eV, consistent with its large band gap and the absence of sub-gap transitions. In contrast, 
the adsorption of guest molecules induces localized states within the gap, giving rise to distinct optical features at lower 
energies. Specifically, SO$_2$ exhibits pronounced absorption peaks in the visible range at 2.56~eV, whereas NO$_2$ 
shows two main features: a transition at 1.29~eV in the infrared and another at 3.06~eV in the visible region, primarily arising 
from excitations between the VBM and molecule-induced unoccupied states. The NO molecule exhibits two characteristic 
absorption bands: a low-energy transition at 2.03~eV, associated with gap-state-mediated excitations, and a higher-energy 
peak at 3.56~eV in the ultraviolet. Similarly, the atmospheric molecule O$_2$ displays two absorption peaks at 2.10~eV and 
2.35~eV; the former lies close to the NO-related transition, which may complicate selective NO detection based on 
photoluminescence measurements. The calculated oscillator strengths confirm that these low-energy transitions are optically 
allowed, highlighting the potential of MOF-5 for gas-selective optical sensing. A comprehensive summary of the electronic 
structures, transition energies, and optical responses is provided in Table~\ref{t1}.

\subsection{Core level shift analysis of MOF-5 with guest molecules}
XPS is a powerful technique for probing the elemental composition, chemical states, and electronic structure of materials, 
making it essential in fields such as surface catalysis\cite{cui2024} and thin-film characterization.\cite{krishna2022} In XPS, 
monochromatic X-rays irradiate the sample, ejecting core electrons via the photoelectric effect. Measuring their kinetic energies 
provides the binding energies (BEs), while differences between the sample and a reference define the core-level shifts (CLS).
\cite{li2024} CLS analysis enables the assessment of a material's chemical integrity and detection of compositional changes. 
It is also highly sensitive to variations in the local electrostatic environment induced by substrates or neighboring molecules.
\cite{sarasola2017} Previous studies show that CLS can vary due to interface dipoles or dielectric screening, even without 
new chemical bonds.\cite{taucher2016,takeuchi2017,jimenez2024} Here, we use XPS simulations to investigate CLS as a 
probe of subtle electrostatic perturbations in the Zn-$2p$ and O-$1s$ core levels of MOF-5 caused by noncovalent guest-host 
interactions. Consistent with our previous electronic and optical analyses, the simulations predict significant CLS only for 
SO$_2$, NO$_2$, NO, and O$_2$, whereas CO$_2$, CO, N$_2$, and H$_2$O induce negligible shifts, within the typical 
experimental resolution of $\pm 0.1$~eV.\cite{greczynski2022,golze2022}

\begin{figure}[]
 \centering
 \includegraphics[width=8.5cm]{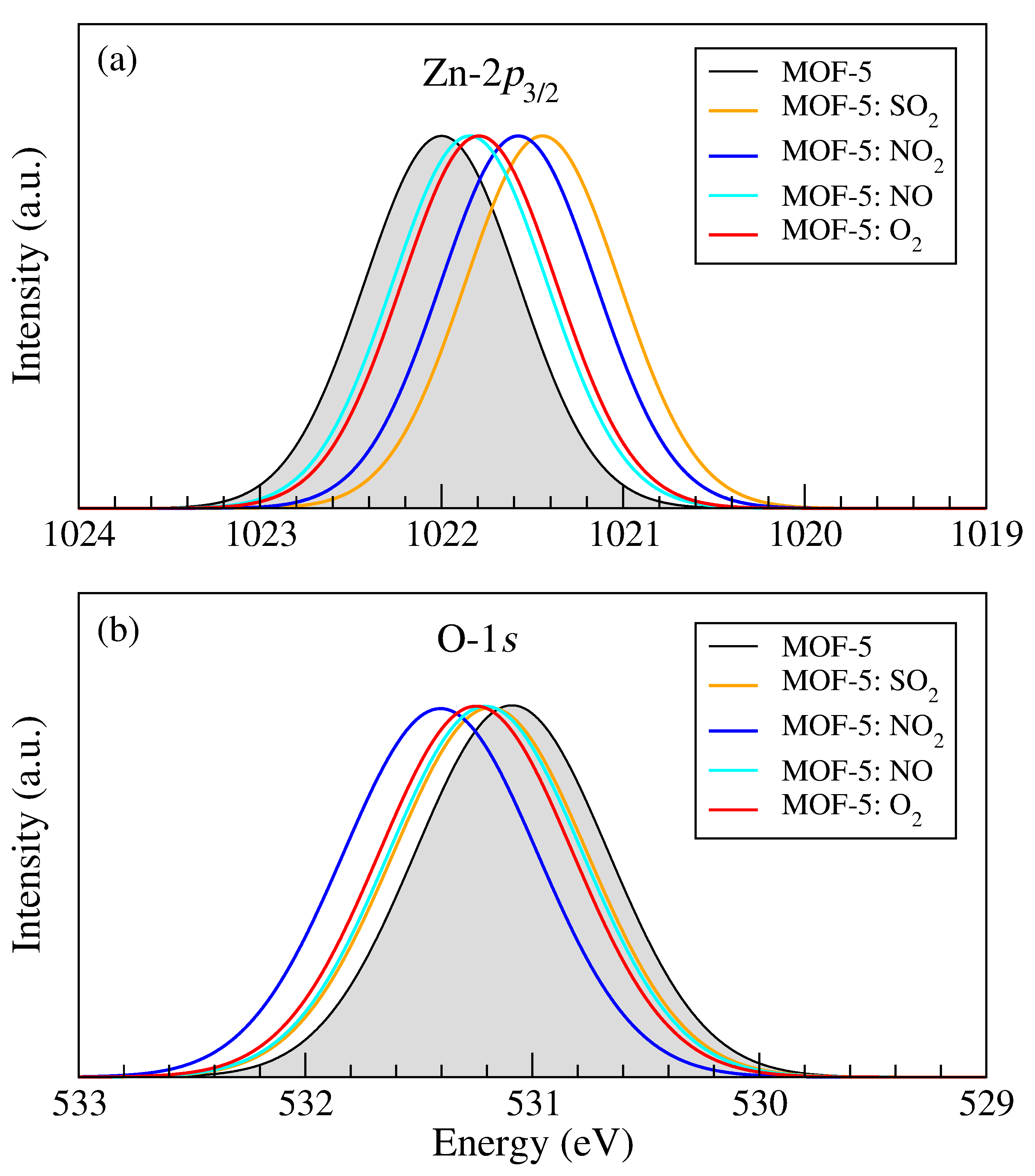}
 \caption{Simulated XPS spectra for pristine MOF-5 and MOF-5 with adsorbed guest molecules SO$_2$, NO$_2$, NO, and O$_2$, 
 showing core-level shifts (CLS) for (a) Zn-$2p$ and (b) O-$1s$. Experimental binding energies of 1022~eV for Zn-$2p_{3/2}$ and 
 531.09~eV for O-$1s$ are used as references.}
 \label{f6}
\end{figure}

Figure~\ref{f6}(a) presents the simulated Zn-$2p$ XPS spectra for pristine MOF-5 and MOF-5 with guest molecules, showing 
a decrease in the BE upon adsorption. The calculated BE shifts are 0.56, 0.42, 0.21, and 0.15~eV for SO$_2$, NO$_2$, O$_2$, 
and NO, respectively. Conversely, Figure\ref{f6}(b) shows that the O-$1s$ peak shifts toward higher binding energies in the 
presence of guest molecules, with calculated shifts of 0.32, 0.14, 0.12, and 0.10~eV for NO$_2$, O$_2$, NO, and SO$_2$, 
respectively. These results are consistent with previous XPS studies on ZnO nanoparticles, which reported an increase in the 
O-$1s$ binding energy upon interaction with O$_2$.\cite{li2012}

We attribute the observed BE shifts to two primary mechanisms: (i) the formation of strong interface dipoles, most pronounced 
for SO$_2$ and NO$_2$, and (ii) spin-spin interactions between the unpaired electrons of NO$_2$, O$_2$, and NO and the 
core-hole final state created upon photoemission.\cite{ivanova2020} For the Zn-$2p$ core level, both interface dipoles and 
spin-spin interactions enhance charge redistribution around the Zn atoms, improving final-state screening and resulting in a 
reduction of the measured BE. In contrast, for the O-$1s$ core level of the linker oxygen atoms, although similar mechanisms 
are present, the dominant effect arises from the local polarization induced by the guest molecules. This polarization increases 
the effective potential at the O sites, leading to less efficient screening of the O-$1s$ core hole and, consequently, a shift toward 
higher BEs. Overall, our XPS simulations demonstrate the high sensitivity of MOF-5 to changes in its local electrostatic 
environment, underscoring its potential as an effective material for molecular detection.

\section{Summary and Conclusions}
We investigate the gas-sensing properties of the MOF-5 metal-organic framework using first-principles calculations based on 
hybrid density functional theory (DFT-HSE06) and time-dependent Hartree-Fock (TDHF) approaches. The adsorption of toxic 
gases (SO$_2$, NO$_2$, NO, CO$_2$, CO) and common atmospheric species (O$_2$, N$_2$, H$_2$O) is analyzed through 
their structural, electronic, and optical responses. Most toxic molecules interact weakly with MOF-5, with binding energies ranging 
from $-0.26$ eV for SO$_2$ to $-0.14$ eV for CO, indicating predominantly dispersive interactions. Among atmospheric species, 
O$_2$ exhibits the strongest adsorption ($-0.55$ eV) while retaining its triplet ground state, whereas H$_2$O forms a hydrogen 
bond and N$_2$ shows negligible binding.

Band-structure and projected density of states analyses reveal that SO$_2$, NO$_2$, NO, and O$_2$ introduce distinct in-gap 
states, providing unique electronic fingerprints for molecular identification, while CO$_2$, CO, N$_2$, and H$_2$O remain 
electronically inactive. Spin-polarized calculations further show that NO$_2$, NO, and O$_2$ preserve their magnetic moments 
within the framework. Importantly, TDHF optical simulations predict pronounced, molecule-specific absorption features in the 
visible range for SO$_2$, NO$_2$, NO, and O$_2$, demonstrating that MOF-5 exhibits highly selective optical responses and 
strong potential for next-generation detection of paramagnetic and optically active gas species. 

Furthermore, X-ray photoelectron spectroscopy (XPS) simulations reveal significant core-level shifts (CLS) in the Zn-$2p$ and 
O-$1s$ states of MOF-5 upon gas adsorption. Pronounced CLS are observed for SO$_2$, NO$_2$, NO, and O$_2$, whereas 
CO$_2$, CO, N$_2$, and H$_2$O induce negligible variations, remaining below typical experimental resolution. These shifts 
arise from strong interface dipoles, most significant for SO$_2$ and NO$_2$, and spin-spin interactions between the unpaired 
electrons of NO$_2$, O$_2$, and NO and the core-hole final state.

Overall, our findings demonstrate that MOF-5 is highly sensitive to subtle electrostatic and electronic perturbations induced by 
guest-host interactions, underscoring its strong potential as a selective, optically active platform for next-generation molecular 
gas sensing.

\begin{acknowledgments}
We acknowledge financial support from the National Agency for Research and Development of Chile (ANID), through projects 
FONDECYT 1230138, Anillo ACT 210059 and FONDECYT POSTDOC 3240440 (P.H.S.). The computational resources 
were provided by Fenix HPC (UNAB) and the supercomputing infrastructure of the NLHPC (CCSS210001).
\end{acknowledgments}

\bibliography{mybibfile}
\end{document}